\documentclass[aps,prb,twocolumn,superscriptaddress,reprint,floatfix,nofootinbib]{revtex4-2}
\usepackage{graphicx}
\usepackage{amsmath,amssymb,amsthm,mathtools,amsfonts}
\usepackage[pdftex, colorlinks=true, linkcolor=blue, citecolor=blue, urlcolor=blue]{hyperref}
\usepackage{newtxtext,newtxmath}

\usepackage{comment, longtable, bbold, xcolor, lipsum}
\usepackage{ulem} 
\usepackage{tikz}
\usetikzlibrary{decorations.pathreplacing, arrows.meta}

\newcommand{\e}{\mathrm{e}}
\newcommand{\ii}{\mathrm{i}}

\begin{document}

\title{Temporal topology and Dyson anomaly in disordered chiral time-varying media}

\author{Thomas F.\ Allard} \email{thomas.allard@uam.es}
\affiliation{Departamento de Física  Teórica de la Materia Condensada, Universidad Autónoma de Madrid, E-28049 Madrid, Spain}
\affiliation{Condensed Matter Physics Center (IFIMAC), Universidad Autónoma de Madrid, E-28049 Madrid, Spain}

\author{Paloma A.\ Huidobro}
\affiliation{Departamento de Física Teórica de la Materia Condensada, Universidad Autónoma de Madrid, E-28049 Madrid, Spain}
\affiliation{Condensed Matter Physics Center (IFIMAC), Universidad Autónoma de Madrid, E-28049 Madrid, Spain}
\affiliation{Instituto Nicolás Cabrera (INC), Universidad Autónoma de Madrid, E-28049 Madrid, Spain}

\begin{abstract}
Time-varying media whose properties are modulated on timescales shorter than the period of the waves propagating within them feature phenomena with no counterpart in static media.
Notable examples include temporal reflection and momentum gaps, as well as disorder-induced wave amplification or temporal topological localization.
The possible interplay between disorder and topology in these systems is however unexplored.
Here, we address this question by studying wave scattering in time-varying media with chiral-symmetric disorder, a temporal analogue of disordered chiral chains.
We identify the temporal counterpart of Dyson's zero-energy anomalous localization, which manifests as a tunable transmission dip within an otherwise amplified spectrum.
Moreover, through a bilayer disordered modulation, we drive the system into a temporal topological Anderson insulator phase, allowing us to engineer a disorder-induced topologically protected temporal interface state.
Crucially, we show that signatures of these features survive once the chiral symmetry constraint is lifted, placing them within potential reach of state-of-the-art experimental platforms.
Besides exploring the fundamental properties of disordered and topological time-varying media, our work may provide new routes to spectral filtering and wave control.
\end{abstract}

\makeatletter
\let\SIsaved@addcontentsline\addcontentsline
\renewcommand{\addcontentsline}[3]{}   
\makeatother

\maketitle

\section{Introduction}
\label{sec:Introduction}

Structuring a material's parameters in time breaks energy conservation, enabling unique phenomena with no counterpart in static systems \cite{felsen1970wave, fante1971transmission, galiffi2022photonics, engheta2023four}.
Of particular interest are sub-cycle changes, where a material's response is varied on a timescale shorter than the period of the waves propagating within it, creating a temporal boundary which induces time refraction and reflection \cite{mendoncca2002time}.
Building on this effect, numerous novel wave properties have been unveiled in time-varying media, from wave control \cite{pacheco2020antireflection,pacheco2020temporal,globosits2024pseudounitary} to tailored amplification \cite{holberg1966parametric, zurita2009reflection, Koutserimpas2018, lee2026analogs, sustaeta2026near} and absorption \cite{hayran2024rozanov,allard2026broadband,globosits2026exceptional}, for low- \cite{reyes2015observation,wang2023metasurface,xiong2025observation,huang2026observation} or high-\cite{galiffi2024optical,guo2026plasmonic} frequency electromagnetic waves, acoustic waves \cite{Kim2024,tong2025observation,liu2026temporal} or water waves \cite{Przadka2012, Apffel2022experimental, Apffel2022frequency}.

While most studies focus on periodic temporal modulation, i.e., the photonic (or phononic) time crystal (PTC) regime, which notably features momentum gaps hosting amplified waves \cite{asgari2024theory}, disordered temporal media have recently attracted attention \cite{Sharabi2021disordered, Carminati2021universal,Apffel2022experimental,kim2023unidirectional, Pierrat2025,Eswaran2025anderson,kim2025statistical}.
When temporal disorder occurs on a short enough timescale, interferences between time-reflected and time-refracted waves lead to broadband exponential wave amplification at all momenta, with momentum-dependent growth rates \cite{Sharabi2021disordered}.
This exponential growth, experimentally observed \cite{Apffel2022experimental}, coincides with temporal localization, analogous to Anderson localization in one spatial dimension \cite{Sharabi2021disordered}.

On the other hand, PTCs can host topological phenomena reminiscent of one-dimensional (1D) spatial topology \cite{lustig2018topological,Ma2019band,lin2024temporally,Ni2025quasicrystal,caballero2026topology,He2026weyl}, including the recently experimentally observed temporally localized topological interface states \cite{ren2025observation,xiong2025observation,tong2025observation}.
Recently, topologically protected \textit{chiral} temporal interface states have also been proposed by Yang et al., based on a mapping between a specific chiral modulation scheme, that conserves the phase accumulated by a wave during each temporal slab, and the Su-Schrieffer-Heeger (SSH) model \cite{Yang2025}.
The same mapping has since been extended to acoustic systems \cite{Sun2026}.

Taken together, these results on disorder and topology raise a natural question: how much of the physics of 1D spatially disordered and topological systems can manifest in time-varying media?
Disordered chiral tight-binding chains, such as the off-diagonal Anderson and disordered SSH models, represent paradigmatic systems with unusual localization phenomena and a rich interplay between disorder and topology.
This is exemplified by Dyson's band-center anomaly \cite{Dyson1953,Theodorou1976,Antoniou1977,Krishna2020,Izrailev2012}, namely, the anomalous absence of exponential Anderson localization for the zero-energy eigenstates, as well as by the topological Anderson insulator (TAI) phase \cite{Mondragon2014,Meier2018,Manda2023,Ding2026}, a peculiar disorder-induced topological phase.
Whether these effects have temporal counterparts and can be achieved using a realistic modulation scheme remains an open question.

In this work, we study a disordered PTC realized from a random piecewise modulation of a medium's refractive index.
Under a chiral modulation scheme, for which a wave propagating in such a medium accumulates the same phase between every temporal interface, we map the temporal transfer-matrix problem to a disordered chiral tight-binding chain with correlated hoppings.
While such a correlated disorder may \textit{a priori} prevent a positive answer to the above question, we show that for quarter-wave momenta, this mapping connects precisely the transmission through the modulated structure onto the zero-energy Lyapunov exponent of a disordered chiral chain with independent nearest-neighbor hoppings.

For a uniformly disordered chiral modulation, this allows us to identify the temporal counterpart of Dyson's zero-energy anomaly, which manifests as a sharp dip in the average transmission growth rate spectrum where the quarter-wave momentum features a distinctive sub-exponential amplification.
Studying then a binary disordered chiral modulation, we demonstrate that a time-varying medium can be driven into a temporal TAI phase, allowing the realization of a disorder-induced temporal topological interface state.
Crucially, we show that clear signatures of these phenomena persist for a realistic modulation with a finite switching time, even though the latter breaks the chiral constraint.
This places our predictions within potential reach of state-of-the-art experimental platforms, such as time-modulated microwave transmission-line metamaterials or time-varying acoustic systems \cite{xiong2025observation,liu2026temporal}.

The manuscript is organized as follows.
After describing the temporal structure and discussing its mapping to a tight-binding chain in Sec.~\ref{sec:Disordered chiral photonic time crystals}, we present our results on the temporal counterparts of Dyson physics in Sec.~\ref{sec:Temporal Dyson anomaly}.
In Sec.~\ref{sec:Temporal topological Anderson insulator}, we study a bilayer modulation and its relation to disordered SSH physics.
Finally, Sec.~\ref{sec:Breaking the chiral symmetry} discusses the introduction of a finite switching time breaking chiral symmetry, and Sec.~\ref{sec:Conclusions} draws conclusions.

\section{Disordered chiral photonic time crystals}
\label{sec:Disordered chiral photonic time crystals}

We study a spatially homogeneous, lossless and non-dispersive medium whose electric permittivity $\varepsilon(t)$ is time-dependent, such that the refractive index of the medium, $n(t) = \sqrt{\varepsilon(t)/\varepsilon_0}$, is a random piecewise function of time.
These instantaneous modulations of the medium's refractive index, realized experimentally through an external pumping, strongly break the conservation of energy and results in a disordered PTC.

\begin{figure}[t]
\centering
\resizebox{0.5\textwidth}{!}{%
\begin{tikzpicture}[x=1.0cm,y=1.0cm,>=Stealth,
  guide/.style={dotted,gray,line width=0.6pt}]
\colorlet{icol}{black}              
\definecolor{sc1}{hsb}{0.42,0.80,0.85}
\definecolor{sc2}{hsb}{0.52,0.80,0.90}
\definecolor{sc3}{hsb}{0.62,0.80,0.95}
\definecolor{sc4}{hsb}{0.72,0.75,0.95}
\definecolor{sc5}{hsb}{0.82,0.75,0.90}
\definecolor{sc6}{hsb}{0.92,0.80,0.90}
\colorlet{sc1}[rgb]{sc1}\colorlet{sc2}[rgb]{sc2}\colorlet{sc3}[rgb]{sc3}
\colorlet{sc4}[rgb]{sc4}\colorlet{sc5}[rgb]{sc5}\colorlet{sc6}[rgb]{sc6}
\def\slabopacity{0.25}             
\def\stepshade{70}                 
\foreach \x in {0,1.15,3.1,3.9,4.5,5.7} { \draw[line width=0.9pt] (\x,1.5) -- (\x,1.40); }
\node at (0,1.22)    {\normalsize $t_1$};
\node at (1.15,1.22) {\normalsize $t_2$};
\node at (3.1,1.22)  {\normalsize $t_3$};
\node at (3.84,1.22) {\normalsize $t_4$};
\node at (4.58,1.22) {\normalsize $t_{N-2}$};
\node at (5.7,1.22)  {\normalsize $t_{N-1}$};
\foreach \a/\b/\y/\c in {-1.3/0/2.28/sc3, 0/1.15/2.19/sc6, 1.15/3.1/2.67/sc1, 3.1/3.9/1.98/sc4,
                         4.5/5.7/2.22/sc5, 5.7/7.0/2.28/sc3}
{ \draw[\c!\stepshade!black,line width=1.1pt] (\a,\y) -- (\b,\y); }
\draw[sc2!\stepshade!black,line width=1.1pt,dashed] (3.9,1.86) -- (4.5,1.86);
\foreach \x/\ya/\yb in {0/2.28/2.19, 1.15/2.19/2.67, 3.1/2.67/1.98, 3.9/1.98/1.86,
                        4.5/1.86/2.22, 5.7/2.22/2.28}
{ \draw[line width=1.1pt,line cap=rect] (\x,\ya) -- (\x,\yb); }
\draw[->] (-1.3,1.5) -- (7.2,1.5) node[right] {\normalsize $t$};
\draw[->] (-1.3,1.5) -- (-1.3,2.95) node[above] {\normalsize $n$};
\node at (-0.65,2.28) [above,inner sep=2pt] {\footnotesize $n_1\,{\equiv}\,n_{\mathrm{init}}$};
\node at (0.575,2.19) [above,inner sep=2pt] {\footnotesize $n_{2}$};
\node at (2.125,2.67) [above,inner sep=2pt] {\footnotesize $n_{3}$};
\node at (3.5,1.98)   [above,inner sep=2pt] {\footnotesize $n_{4}$};
\node at (5.1,2.22)   [above,inner sep=2pt] {\footnotesize $n_{N-1}$};
\node at (6.35,2.28)  [above,inner sep=2pt] {\footnotesize $n_{N}\,{\equiv}\,n_{\mathrm{fin}}$};
\begin{scope}[yshift=-0.62cm]
\foreach \a/\b/\c in {-1.3/0/sc3, 0/1.15/sc6, 1.15/3.1/sc1, 3.1/3.9/sc4, 3.9/4.5/sc2, 4.5/5.7/sc5, 5.7/7.0/sc3}
{ \fill[\c,fill opacity=\slabopacity] (\a,0) rectangle (\b,1.4); }
\draw[dashed] (-1.3,0) -- (7.0,0); \draw[dashed] (-1.3,1.4) -- (7.0,1.4);
\draw[dashed] (-1.3,0) -- (-1.3,1.4); \draw[dashed] (7.0,0) -- (7.0,1.4);
\foreach \x in {0,1.15,3.1,3.9,4.5,5.7} { \draw[icol] (\x,0) -- (\x,1.4); }
\foreach \x/\w/\l in {0/1.15/{2}, 1.15/1.95/{3}, 3.1/0.8/{4}, 4.5/1.2/{N-1}, 5.7/1.3/{N}}
{
  \draw[->,line width=0.6pt] (\x,0.7) -- ({\x+0.42},{0.7+0.62*0.42/\w});
  \draw[->,line width=0.6pt] (\x,0.7) -- ({\x+0.42},{0.7-0.62*0.42/\w});
  \node[anchor=south,inner sep=1pt] at ({\x+0.40},{0.7+0.62*0.42/\w}) {\tiny $D^{+}_{\l}$};
  \node[anchor=north,inner sep=1pt] at ({\x+0.40},{0.7-0.62*0.42/\w}) {\tiny $D^{-}_{\l}$};
}
\draw[->,line width=0.6pt] (-1.3,0.7) -- (-0.88,{0.7+0.62*0.42/1.3});
\node[anchor=south,inner sep=1pt] at (-0.9,{0.7+0.62*0.42/1.3}) {\tiny $D^{+}_{1}$};
\node at (4.2,0.7) {\tiny $\dots$};
\foreach \x in {0,1.15,3.1,3.9,4.5,5.7} { \draw[guide] (\x,1.62) -- (\x,1.4); }
\foreach \x in {0,1.15,3.1,3.9,4.5,5.7} { \draw[guide] (\x,0) -- (\x,-1.75); }
\node at (0.575,-0.6) {\normalsize $\Delta t_2$};
\draw[<->] (0.0,-0.35) -- (1.15,-0.35);
\colorlet{lk1}{sc3!50!sc6!67!sc1}  
\colorlet{lk2}{sc6!50!sc1!67!sc4}  
\colorlet{lk3}{sc1!50!sc4!67!sc2}  
\colorlet{lk4}{sc4!50!sc2!67!sc5}  
\colorlet{lk5}{sc2!50!sc5!67!sc3}  
\foreach \a/\b/\w/\c in {0/1.15/2.0/lk1, 1.15/3.1/0.6/lk2, 3.1/3.9/3.4/lk3, 4.5/5.7/1.8/lk5}
{ \draw[\c,line width=\w pt] (\a,-1.75) -- (\b,-1.75); }
\draw[lk4,line width=2.6pt,dash pattern=on 3.5pt off 3pt] (3.9,-1.75) -- (4.5,-1.75);
\foreach \x in {0,1.15,3.1,3.9,4.5,5.7} { \fill[gray!70] (\x,-1.75) circle (0.17); }
\node at (0.575,-1.41) {\normalsize $g_2$};
\node at (2.125,-1.41) {\normalsize $g_3$};
\node at (3.5,-1.41)   {\small $g_4$};
\node at (4.2,-1.41)   {\small $\dots$};
\node at (5.1,-1.41)   {\normalsize $g_{N-1}$};
\end{scope}
\end{tikzpicture}}
\caption{Mapping between a disordered chiral photonic time crystal and a tight-binding chain. Top panel: a spatially homogeneous material whose refractive index $n(t)$ is a random piecewise function of time realizes a disordered photonic time crystal. Middle panel: the succession of temporal interfaces $t_m$ transforms an initial forward propagating wave $D^+_1=D_\mathrm{init}^+$ into forward and backward propagating waves $D^+_N=D_\mathrm{fin}^+$ and $D^-_N=D_\mathrm{fin}^-$. Bottom panel: By tuning the temporal slabs durations such that $\Delta t_m / n_m$ stays constant, the temporal transfer matrix problem can be mapped into a chiral tight-binding chain with correlated random nearest-neighbor hoppings $g_m$ [see Eq.~\eqref{eq:g_m}].}
\label{fig:sketch-colors}
\end{figure}
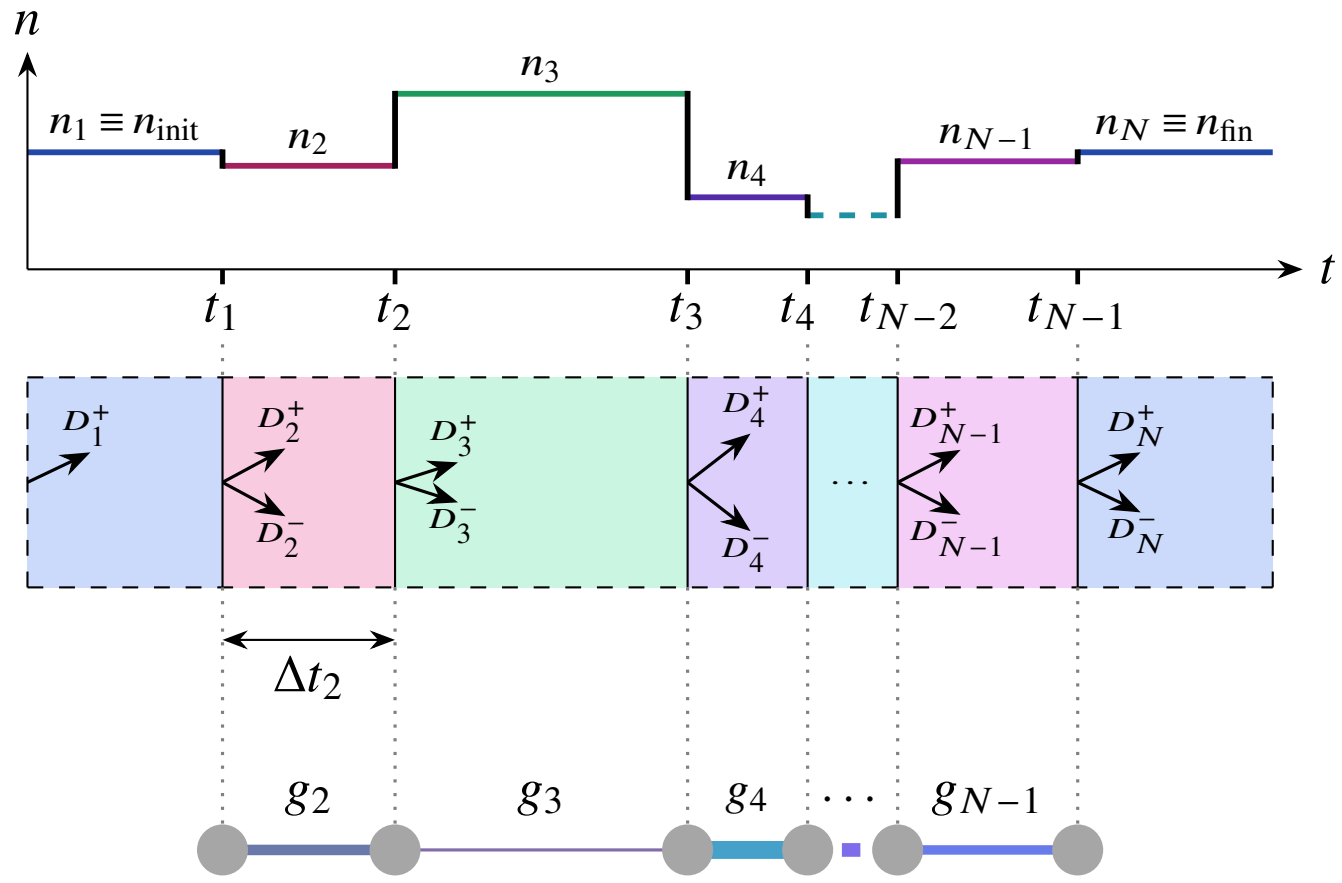

We consider the general temporal structure presented in Fig.~\ref{fig:sketch-colors}, composed of $N-1$ temporal interfaces at times $t_j$ separating $N$ temporal slabs of random indices $n_m$ with duration $\Delta t_m=t_{m}-t_{m-1}$.
The initial and final slabs, representing the medium before and after the modulation scheme, are denoted as $n_1 \equiv n_\mathrm{init}$ and $n_{N}\equiv n_\mathrm{fin}$, respectively.

\subsection{Temporal transfer matrix}
\label{sec:Temporal transfer matrix}

To study how this disordered temporal structure impacts wave propagation, we employ the temporal transfer matrix method \cite{lustig2018topological,ramaccia2021temporal,Xu2022generalizedTTMM}, which has been used to describe state-of-the-art experiments \cite{xiong2025observation}.
To this end, we use the fact that the displacement field $D$ is continuous at a temporal interface \cite{mendoncca2002time} to define the interface fields $D(t_j)\equiv D_j$.
We then decompose the displacement field inside a slab $m$ in terms of its forward $D^{+}_m$ and backward $D^{-}_m$ propagating modes, so that for times $0 \leq t \le \Delta t_m$,
\begin{equation}\label{eq:pmdecomposition}
  D(t_{m-1}+t) = D_m^{+} \e^{-\ii \omega_m t}
       + D_m^{-}\e^{+\ii \omega_m t}.
\end{equation}
Here, the wave's frequency during slab $m$, $\omega_m = ck/n_m$ is, importantly, not conserved through the structure, in contrast with the wavenumber $k$ that is conserved at any time due to spatial homogeneity.

As detailed in the Supplemental Information (SI) \cite{SupplementalInformation}, Maxwell's equations lead to the following transfer matrix equation for the forward and backward waves:
\begin{equation}\label{eq:transfer matrix}
    \begin{pmatrix} D_{m+1}^+ \\ D_{m+1}^- \end{pmatrix}
    = \mathbf{T}^\pm_m \begin{pmatrix} D_{m}^+ \\ D_{m}^- \end{pmatrix},
\end{equation}
with the transfer matrix
\begin{equation}\label{eq:T_m}
    \mathbf{T}^\pm_m =  \mathbf{S}_m \mathbf{P}_m = \begin{pmatrix} \mathfrak{t}_{m} & \mathfrak{r}_{m} \\ \mathfrak{r}_{m} & \mathfrak{t}_{m} \end{pmatrix} \begin{pmatrix} e^{-\ii \varphi_m} & 0 \\ 0 & e^{\ii \varphi_m} \end{pmatrix}.
\end{equation}
The matrix $\mathbf{S}_m$ contains the transmission $\mathfrak{t_m}=(1+\rho_m)/2$ and reflection $\mathfrak{r_m}=(1-\rho_m)/2$ temporal transmission and reflection coefficients corresponding to an instantaneous change of index from $n_m$ to $n_{m+1}$, with $\rho_m = n_{m+1}/n_m$ the index contrast \cite{mendoncca2002time}.
In this temporal scattering setup, it is important to note that a reflected wave corresponds to a transmitted backward propagating or phase-conjugated wave, also interpreted as a negative frequency wave \cite{mendoncca2002time,pendry2008time}.
The propagation matrix $\mathbf{P}_m$, on the other hand, accounts for the phase $\varphi_m = kc\Delta t_m/n_m$ accumulated by the wave during the slab $m$.
The displacement field before turning on the modulation $D(t_0)=D_1^+$, which contains a forward propagating component only, therefore transforms through the whole temporal structure as
\begin{equation}
    \begin{pmatrix} D_{N}^+ \\ D_{N}^- \end{pmatrix}
    = \mathbf{M}^\pm_N
    \begin{pmatrix} D_1^+ \\ 0 \end{pmatrix},
\end{equation}
with the product of matrices $\mathbf{M}^\pm_N = \mathbf{T}^\pm_{N-1}\dots \mathbf{T}^\pm_{1}$.
The total transmission and reflection coefficients thus read
\begin{equation}
    \mathrm{T} = |D_{N}^+|^2 / |D_{1}^+|^2  \quad \mathrm{and}\quad \mathrm{R} = |D_{N}^-|^2 / |D_{1}^+|^2.
\end{equation}
Crucially, the absence of energy conservation allows wave amplification, so that T and R can surpass unity, while one has on the other hand the momentum conservation law \cite{galiffi2022photonics}
\begin{equation}\label{eq:TminusR}
    \mathrm{T} - \mathrm{R} = \frac{n_\mathrm{fin}}{n_\mathrm{init}}.
\end{equation}
Finally, it is interesting to note that as we consider here a random sequence of refractive indices, it is the disorder itself that governs index jumps, and that thus leads to wave amplification \cite{Sharabi2021disordered}.
This is in stark contrast to spatial disorder leading to the suppression of transmission through Anderson localization \cite{Anderson1958}.

\subsection{Mapping to a disordered chiral tight-binding chain}
\label{sec:Mapping to a disordered chiral tight-binding chain}

Inspired by a recent work unveiling the mapping between a bilayer PTC and a dimerized chiral tight-binding chain \cite{Yang2025}, we show here how the above disordered PTC can be, under certain conditions, mapped into a disordered chiral tight-binding chain.

As discussed in the SI \cite{SupplementalInformation}, the transfer matrix equation \eqref{eq:transfer matrix} in the forward and backward waves basis can be equivalently rewritten as the following recursion relation for the displacement interface fields 
\begin{align}\label{eq:recursion-general}
  &\frac{D_{m-1}}{n_m\, \sin\varphi_m} + \frac{D_{m+1}}{n_{m+1}\,  \sin\varphi_{m+1}} \nonumber
  \\ &=\;
  \left(\frac{\cos\varphi_m}{n_m\,  \sin\varphi_m} + \frac{\cos\varphi_{m+1}}{n_{m+1}\,  \sin\varphi_{m+1}}\right)D_m,
\end{align}
where we have been limiting ourselves to wavenumbers such that $\sin\varphi_m\neq0$, and where $m\in[2,N-1]$ belongs to the modulated part of the sequence.

We now impose the \textit{chiral condition} 
\begin{equation}\label{eq:chiral condition}
    \frac{c\Delta t_m}{n_m} = \tilde{d},
\end{equation}
which implies that the wave propagates the same distance $\tilde{d}$ in every slab of the structure, so that the accumulated phase $\varphi_m = \varphi \equiv k\tilde{d}$ is constant during the structure.
Importantly, this makes the wave transmission and reflection coefficients periodic in the wavenumber $k$ with period $\pi/\tilde{d}$.
In practice, while the slab indices $n_m$ are disordered, their duration $\Delta t_m$ can be tuned such that $\Delta t_m = n_m\tilde{d}/c$, making indices and durations connected.
This condition leads the recursion to read
\begin{equation}\label{eq:recursion-chiral}
 Z_m D_{m-1} +Z_{m+1}D_{m+1} = \epsilon (Z_{m} + Z_{m+1})D_m,
\end{equation}
with $Z_m = \sqrt{\mu_0/\varepsilon_m}$ the wave impedance, and where the effective energy term $\epsilon=\cos k \tilde{d}$.
By defining the scaled fields $\mathcal{D}_m = \sqrt{1/n_m + 1/n_{m+1}}D_m$, this condition leads the recursion to take the form of the chiral tight-binding equation
\begin{equation}\label{eq:recursion-chiral-scaled}
  g_m\,\mathcal{D}_{m-1} + g_{m+1}\,\mathcal{D}_{m+1}
  = \epsilon\,\mathcal{D}_m,
\end{equation}
where the effective nearest-neighbor hopping terms
\begin{equation}\label{eq:g_m}
    g_m = \frac{Z_m}{\sqrt{(Z_{m-1}+Z_m)(Z_m+Z_{m+1})}}.
\end{equation}
We note that the same mapping has been recently found for spatial random coaxial cables \cite{Whittaker2026}. Moreover, the same chiral condition has been used in the context of photonic time quasicrystals \cite{Ni2025quasicrystal}.
We also note that the particular case of $\sin k\tilde{d}=0$ corresponds to transparent wavenumbers as it removes the impedance mismatch during the modulation. In this case, the temporal structure turns into a single interface between $n_\mathrm{init}$ and $n_\mathrm{fin}$.
In the following, unless otherwise stated, we consider $n_\mathrm{init}=n_\mathrm{fin}$.

In the ordered bilayer case, the recursion \eqref{eq:recursion-chiral-scaled} corresponds to a typical chiral chain, which has allowed the prediction of chirally-protected topological temporal interface states by analogy with the SSH model \cite{Yang2025}.
Importantly, by contrast, the disordered case considered here does not map to a usual disordered chiral chain such as the well-studied off-diagonal Anderson model \cite{Dyson1953,Theodorou1976,Antoniou1977,Izrailev2012} or disordered SSH model \cite{Mondragon2014,Meier2018,Manda2023,Ding2026}.
Indeed, disorder makes the hopping terms \eqref{eq:g_m} correlated up to two neighboring slabs, so that they are not independent random variables even if the refractive indices are.
As correlation can drastically change the localization behavior \cite{Cheraghchi2005}, this leaves open the question whether the physics of the above-mentioned disordered chiral models, such as Dyson's anomaly or TAI phases can be leveraged in PTCs or not.
From Eq.~\eqref{eq:recursion-chiral}, however, one notes that the specific case of $\epsilon=0$ does remove the correlations.
This corresponds to the quarter-wave condition $k\tilde{d}=\pi/2$ that makes the structure to act as a temporal Bragg mirror, and which has been associated, in the single interface case, to antireflection temporal coating \cite{pacheco2020antireflection}.
At that momentum, the PTC thus maps exactly to a zero-energy disordered chiral chain with independent nearest-neighbor hoppings.
This point is of particular interest, as it corresponds to the chiral point for which the zero-energy eigenstates have been shown to feature a diverging localization length associated to the Dyson singularity in the density of states \cite{Dyson1953,Thouless1972}, as well as to disorder-induced topological phase transitions \cite{Mondragon2014,Meier2018}.
These phenomena can be studied analytically through the so-called zero-energy Lyapunov exponent of the recursion relation \eqref{eq:recursion-chiral}, defined as \cite{Comtet2013}
\begin{equation}\label{eq:Lyapunov}
    \gamma(0) \equiv \lim_{N\to\infty}\frac{1}{N}\ln\left\| \mathbf{M}_N \right\|.
\end{equation}
In the above equation, $\|.\|$ is the Frobenius norm and $\mathbf{M}_N$ is the total transfer matrix corresponding to the recursion \eqref{eq:recursion-chiral} at $\epsilon=0$, which we discuss in the SI \cite{SupplementalInformation}.
Importantly, we show in the SI that in the limit of large $N$, the Lyapunov exponent \eqref{eq:Lyapunov} corresponds exactly to half the exponential growth rate per temporal slab of the transmission through the temporal structure, so that one also has
\begin{equation}\label{eq:Lyapunov Transmission}
    \gamma(0) =\lim_{N\to\infty}\frac{1}{2N}\ln(\mathrm{T}).
\end{equation}
In the remainder of this paper, we study whether this correspondence allows us to leverage the peculiar properties of disordered chiral chains into unique wave scattering characteristics in PTCs.
We start by the homogeneously disordered chiral PTC, which maps at the quarter-wave condition to an off-diagonal Anderson model, and then study the bilayer case, that maps for that precise momentum to the disordered SSH model.

\section{Temporal Dyson anomaly}
\label{sec:Temporal Dyson anomaly}

We start by considering an homogeneously disordered chiral temporal structure, as represented in Fig.~\ref{fig:sketch-colors}.
To this end, we fix the successive refractive indices $n_m$, $m\in[2,N-1]$ to random variables uniformly distributed in the interval $[n_0(1-W);n_0(1+W)]$, and assume the chiral condition $c\Delta t_m/n_m=\tilde{d}$.
In this disordered PTC, the modulation depth corresponds solely to the disorder strength $W$, so that any amount of disorder results, for a long enough structure, in the onset of wave amplification.
Conversely, the limit of no disorder corresponds to a temporally uniform slab.

The response of the structure depends however heavily on the wavenumber $k$ of the initially propagating wave.
As discussed in the previous section, the growth rate of the transmission coefficient of the structure for the quarter wave condition $k\tilde{d}=\pi/2$ can be mathematically mapped to the zero-energy Lyapunov exponent of a disordered chiral tight-binding chain.
In the case of homogeneous disorder, such a chain is known to host a diverging amount of anomalously localized zero-energy eigenmodes, the Dyson singularity in the density of states \cite{Dyson1953}.
Intriguingly, these peculiar eigenstates, which originate precisely from chiral symmetry, feature a diverging localization length, i.e., $\gamma(0)=0$, and present an anomalous localization following a stretched-exponential with exponent $1/2$, an effect known as Dyson's band-center anomaly \cite{Soukoulis1981, Izrailev2012, Krishna2020}.
It is noteworthy that this phenomenon is in stark contrast with the usual Anderson exponential localization of eigenstates in 1D \cite{Anderson1958}.
In fact, all the eigenstates with a non-zero energy do feature a standard exponential localization.

\begin{figure}
    \includegraphics[width=\columnwidth]{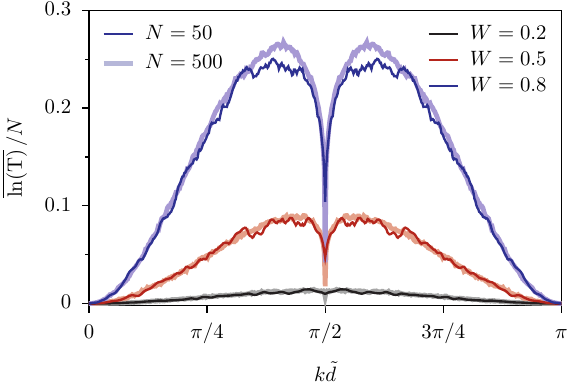}
    \caption{Averaged growth rate per temporal slab of the transmission $\overline{\ln(\mathrm{T})}/N$ for increasing disorder strength $W$ in a disordered chiral PTC. The sharp transmission dip at $k\tilde{d}=\pi/2$, which approaches zero for large temporal structures, reflects the temporal counterpart of Dyson's zero-energy anomaly. The data have been averaged over 100 disorder configurations, and the mean refractive index $n_0=5$.}
    \label{fig:Dyson - Lyapunov}
\end{figure}

In terms of the PTC under consideration, we expect this physics to translate into a sharp dip in transmission at the quarter-wave condition $k\tilde{d}=\pi/2$, contrasting with all the other momenta which present a proper exponential amplification.
This is precisely what we observe in Fig.~\ref{fig:Dyson - Lyapunov}, where we show the computed transmission spectrum in terms of the averaged growth rate per temporal slab, $\overline{\ln(\mathrm{T})}/N$.

As visible, an increase of disorder strength $W$ increases the amplification rate in the whole spectrum since it increases the average impedance contrast between temporal slabs.
In the middle of the spectrum, however, the chiral modulation induces the predicted sharp dip in transmission.
As the modulation lasts more time, i.e., as $N$ increases, the global transmission $\mathrm{T}$ naturally increases, but the dip in exponential \textit{growth rate} approaches $0$.
We note that this dip in transmission differs fundamentally from those produced by defects \cite{lin2024temporally} or topological interface states \cite{xiong2025observation}.
Indeed, rather than arising from a single localized state, the Dyson anomaly is associated with a diverging density of states at zero-energy \cite{Dyson1953}.
For waves with wavenumbers such that $\sin(k\tilde{d})=0$, we do not observe amplification either.
As discussed in Sec.~\ref{sec:Disordered chiral photonic time crystals}, this stems from the fact that these momenta remove the index mismatch during the modulation.
We note that this particularity of the photonic structure is not present in usual tight-binding disordered chiral chains, for which these wavenumber present, in contrary, the largest localization rate.

\begin{figure}[t]
    \includegraphics[width=\columnwidth]{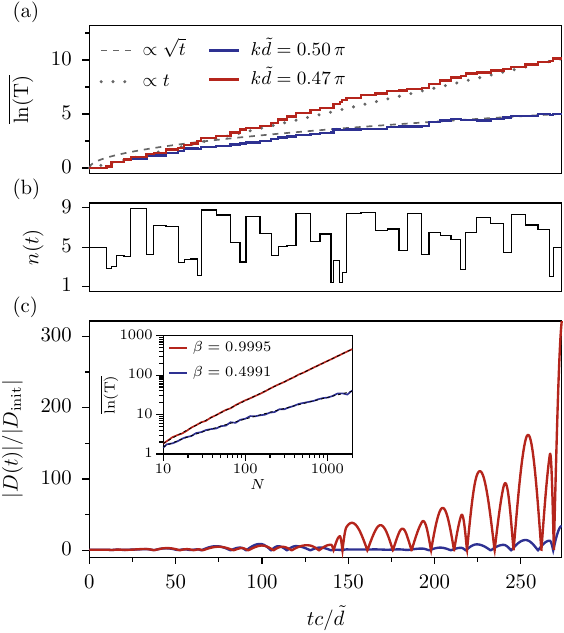}
    \caption{(a) Stretched-exponential amplification at the quarter-wave condition directly visible from the transmission increase along the temporal structure. Other momenta present the usual exponential amplification. Data averaged over $100$ disorder configurations.
    (b) Typical disordered time-dependent sequence $n(t)$ under consideration.
    (c) Total displacement field $|D(t)|$ in units of the initial one along the temporal structure for the disorder realization shown in panel (b).    
    Inset: Fit of the stretched-exponential exponent $\beta$ using long temporal structures with $N\gg1$.
    In all the figure $W=0.8$, $n_0=5$ and, except in the inset, $N=50$.}
    \label{fig:Dyson - scaling}
\end{figure}

While the exponential growth rate tends to $0$ at $k\tilde{d}=\pi/2$, it does not mean that the transmission is not amplified.
Indeed, instead of exponential amplification, Dyson's zero-energy anomaly leads to the stretched-exponential amplification $\mathrm{T}\sim\e^{c\sqrt{N}}$, where $c$ is a positive constant.
To verify this feature, we show in Fig.~\ref{fig:Dyson - scaling}(a) the log-averaged transmission along a strongly disordered temporal structure as a function of the normalized time $tc/\tilde{d}$, for two different wavenumbers.
The modulation lasts for $N=50$ temporal slabs, a figure far from the thermodynamic limit, but closer to experimental feasibility \cite{xiong2025observation}.
While a clear exponential amplification is observed for a wave with $k\tilde{d}=0.47\pi$ (red curve), a wave with a wavenumber at exactly $k\tilde{d}=0.50\pi$ features a characteristic sub-exponential growth (blue curve).
To confirm that the stretched-exponential is indeed of square-root type, we show as an inset in panel (c) a fit for large values of $N$.
For $k\tilde{d}=\pi/2$, we find $\mathrm{T}\propto e^{cN^\beta}$ with $\beta=0.4991$, confirming the predicted behavior up to finite size effects.
We note that the same stretched-exponential scaling has been reported in the spatial case for random dielectric multilayers, where it appears as an anomalously slow decay \cite{nascimento2007scaling}.

In Fig.~\ref{fig:Dyson - scaling}(b)-(c), we also show computations for a given disorder configuration, without any averaging.
Panel (b) presents the typical index modulation along the structure: the chiral constraint forces slabs of larger refractive indices to last longer, while slabs of smaller indices to be of shorter duration.
In panel (c), we show the temporal evolution of the amplitude of the total displacement field $|D(t)|$ in units of the initial one.
Both momenta present a displacement field being amplified along the temporal structure, but the difference between the exponentially (red curve) and sub-exponentially (blue curve) amplified mode is here clearly noticeable.
Moreover, as we show here the sum of the forward and backward propagating modes, we observe destructive interferences, i.e., zeros of $|D(t)|$, every time the wave travels half a wavelength.

\section{Temporal topological Anderson insulator}
\label{sec:Temporal topological Anderson insulator}

We now study disordered binary modulations. Indeed, once the chiral condition \eqref{eq:chiral condition} is fixed, the mapping between the zero-energy Lyapunov exponent of the recursion \eqref{eq:recursion-chiral} and the transmission through the temporal structure does not imply anything on the form of the function $n(t)$.
This allows us to explore a temporal structure defined as
\begin{equation}\label{eq:binary modulation}
        n_m =
        \begin{cases}
        n_{\mathrm{A},j=m/2}, & \text{$m$ even}, \\
        n_{\mathrm{B},j=(m-1)/2}, & \text{$m$ odd},
        \end{cases}
\end{equation}
with $j$ now indexing the cells of such a bipartite temporal lattice, composed of a total of $N=2M+1$ temporal slabs.
The initial and final slabs are fixed as $n_1 = n_{\mathrm{B},0}=n_N = n_{\mathrm{B},M} = n_\mathrm{B}$, while the others are $n_{\mathrm{A}(\mathrm{B}),j} = n_{\mathrm{A}(\mathrm{B})}(1+x_{\mathrm{A}(\mathrm{B}),j})$, with $x_{\mathrm{A}(\mathrm{B}),j}$ a random variable drawn from a uniform distribution $\mathcal{U}(-W_{\mathrm{A}(\mathrm{B})},+W_{\mathrm{A}(\mathrm{B})})$.

Following the mapping discussed in Sec.~\ref{sec:Mapping to a disordered chiral tight-binding chain}, the temporal transfer matrix recursion of this modulation scheme can be represented as a disordered chiral dimerized chain with correlated nearest-neighbor hoppings.
For the chiral wavenumber $k\tilde{d}=\pi/2$, we therefore obtain exactly the zero-energy physics of the disordered SSH model.
As discussed in the SI \cite{SupplementalInformation}, in that model the zero-energy Lyapunov exponent is set by the difference of log-averaged inter- and intra-cell couplings, which can be computed analytically through an ensemble average over disorder configurations \cite{Mondragon2014}.
In terms of the disordered PTC, it reads
\begin{equation}\label{eq:gamma0 dimerized}
    \gamma(0) = \frac{1}{2}|\langle \ln n_\mathrm{A} \rangle - \langle \ln n_\mathrm{B} \rangle| = \frac{1}{2}\left| \ln\frac{n_\mathrm{A}}{n_\mathrm{B}} + I(W_\mathrm{A}) - I(W_\mathrm{B})\right|,
\end{equation}
with $\langle.\rangle$ the temporal average for a given disorder realization, and where
\begin{align}\label{eq:I(W)}
    I(W_{\mathrm{A}(\mathrm{B})}) =& \frac{1}{2W_{\mathrm{A}(\mathrm{B})}}\Big[ (1+W_{\mathrm{A}(\mathrm{B})})\ln(1+W_{\mathrm{A}(\mathrm{B})}) \nonumber
    \\
    &-  (1-W_{\mathrm{A}(\mathrm{B})})\ln(1-W_{\mathrm{A}(\mathrm{B})})\Big] - 1.
\end{align}
In the remaining of this section, we use this result to identify signatures of disordered SSH physics in the considered disordered chiral time-varying media.

\subsection{Uniform bilayer disorder}
\label{sec:Uniform disorder}

\begin{figure}
    \includegraphics[width=\columnwidth]{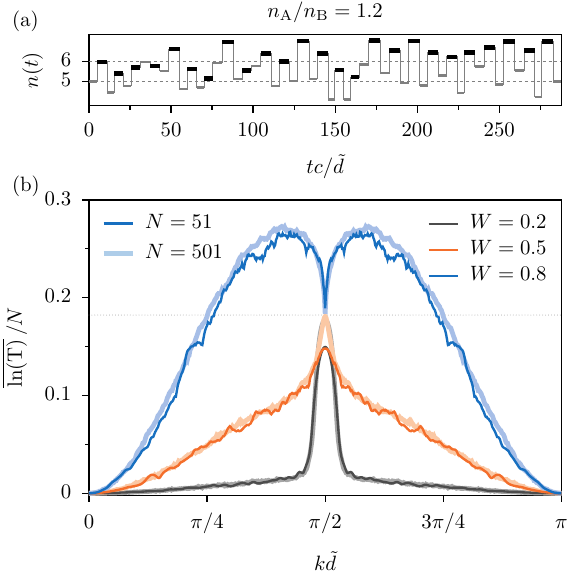}
    \caption{(a) Disordered binary temporal structure under consideration, for $W_\mathrm{A}=W_\mathrm{B}=W=0.2$. Thin grey and thick black solid lines show, respectively, odd and even temporal slabs. The dashed lines indicate the mean $n_\mathrm{A}$ and $n_\mathrm{B}$ values.
    (b) Same quantities as in Fig.~\ref{fig:Dyson - Lyapunov}, but in a chiral PTC featuring a binary modulation with $n_\mathrm{A}/n_\mathrm{B}=1.2$ and uniform disorder $W$.
    The chiral symmetry fixes the amplification rate at $k\tilde{d}=\pi/2$ to $\ln(n_\mathrm{A}/n_\mathrm{B})$ (thin dotted line), inducing the spectrum to feature either a peak or a dip at that point.
    The data have been averaged over 100 disorder configurations, and, as in the remaining, $n_\mathrm{B}=5$.}
    \label{fig:Dimerized - Lyapunov}
\end{figure}

We start by studying a uniformly disordered binary structure.
This amounts to consider $n_\mathrm{A} \neq n_\mathrm{B}$ while $W_\mathrm{A}=W_\mathrm{B}=W$.
A typical disorder configuration of this temporal structure is shown in Fig.~\ref{fig:Dimerized - Lyapunov}(a), where the odd and even slabs are represented as thin grey and thick black lines, respectively.
In this case, the non-disordered limit corresponds to a regular binary PTC, which features a momentum gap containing amplifying modes \cite{lustig2018topological}.
For waves that fall within this window of momenta, the transmission through the structure is thus amplified exponentially, with a maximum growth $\mathrm{T}\sim(n_\mathrm{A}/n_\mathrm{B})^N$ for $n_\mathrm{A}>n_\mathrm{B}$.

As visible from the expression \eqref{eq:gamma0 dimerized}, a uniform disorder leads to the cancellation of its amplifying effects for the specific chiral wavenumber $k\tilde{d}=\pi/2$, which keeps an amplification rate given by the averaged contrast only.
We show this effect in Fig.~\ref{fig:Dimerized - Lyapunov}, where we represent the log-averaged transmission per temporal slab as a function of the normalized momentum $k\tilde{d}$, for a temporal structure with $n_\mathrm{A}/n_\mathrm{B}=1.2$.
As the disorder strength is increased from $W=0.2$ to $W=0.5$, the transmission transitions from a peak in the middle of the spectrum (black curve), which originates from the momentum gap of the clean binary PTC, to a spectrum that is broadly amplified by disorder (orange curve).
At a further larger disorder strength (blue curve), the amplification rate grows for all wavenumber except the chiral one, for which $\mathrm{T}\sim(n_\mathrm{A}/n_\mathrm{B})^N$ for large enough $N$, as shown by the thin dotted line.
Interestingly, a binary chiral modulation thus allows one to fix the transmission growth at the quarter-wave momentum to a value tunable by $n_\mathrm{A}/n_\mathrm{B}$, while increasing it at all other momenta through an increase of disorder.

\subsection{Topological phase transition}
\label{sec:Topological phase transition}

\begin{figure}
    \includegraphics[width=0.95\columnwidth]{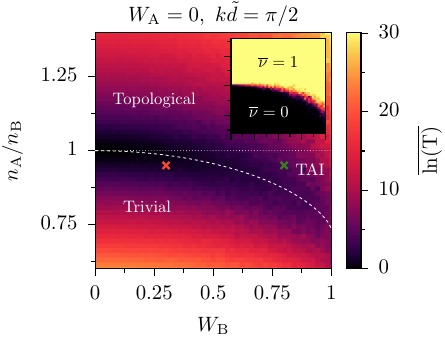}
    \caption{Log-averaged transmission $\overline{\ln(\mathrm{T})}$ as a function of the index contrast $n_\mathrm{A}/n_\mathrm{B}$ and the disorder strength $W_\mathrm{B}$, for quarter-wave momentum.
    A sharp dip in transmission follows the topological phase transition whose analytical boundary is indicated by a white dashed line.
    An imbalance between the even and odd disorder strengths induces a disorder-induced topological phase transition, driving the disordered time-varying medium into a temporal TAI phase.
    The temporal structure contains $N=51$ slabs and the average has been carried on $100$ disorder configurations.
    Inset: Averaged real space winding number $\overline\nu$ in the same parameter region, computed from the Hamiltonian of the effective tight-binding chain \eqref{eq:recursion-chiral-scaled}. The fluctuations close to the topological transition are finite size effects.
    }
    \label{fig:Topological phase transition}
\end{figure}

One of the main features of the disordered SSH model is the existence of disorder-induced topological phase transitions \cite{Mondragon2014}.
In the topological phase, the zero-energy Lyapunov exponent corresponds to the inverse localization length of the topological edge states of the chain \cite{Asboth2016}.
Precisely at the topological phase transition, such a localization length diverges, i.e., the Lyapunov exponent vanishes.

As visible from Eq.~\eqref{eq:gamma0 dimerized}, without disorder ($W_\mathrm{A}=W_\mathrm{B}=0$) the argument of the absolute value can be positive if and only if $n_\mathrm{A}>n_\mathrm{B}$.
This corresponds to the usual topological phase of the SSH model where inter-cell couplings are larger than the intra-cell ones, and the absolute value argument corresponds to the inverse localization length of the topological edge states in that case \cite{SupplementalInformation, Asboth2016}.
Interestingly, one also deduces from Eq.~\eqref{eq:gamma0 dimerized} that an imbalance between $W_\mathrm{A}$ and $W_\mathrm{B}$ can make that argument positive, and can hence allow for a topological phase, even while $n_\mathrm{A}<n_\mathrm{B}$.
This property arises directly from the fact that the topology of the disordered chain is dictated by the geometric mean of the hoppings instead that by their arithmetic mean, so that decrease and increase of the hoppings by disorder do not cancel out.
It allows the transition from a trivial to a topological phase by increasing the disorder strength, the so-called TAI phase \cite{Meier2018}.

To create an imbalance in disorder in our temporal structure, we fix in the following $W_\mathrm{A}=0$ and modulate only the odd temporal slabs.
We show in Fig.~\ref{fig:Topological phase transition} the log-averaged transmission at the quarter-wave momentum $k\tilde{d}=\pi/2$ as a function of both the average contrast $n_\mathrm{A}/n_\mathrm{B}$ and the disorder strength $W_\mathrm{B}$.
A clearly distinguishable low transmission region is visible in black along a curve bending into the $n_\mathrm{A}/n_\mathrm{B}<1$ region.
As expected, such a transmission dip follows the exact analytical $\gamma(0)=0$ white dashed line, thus allowing to reconstruct the topological phase transition as a function of disorder from transmission measurements.
Importantly, all along the transition, the system behaves as the homogeneously disordered medium considered in Sec.~\ref{sec:Temporal Dyson anomaly}, implying the previously discussed stretched-exponential amplification.

To ensure the fact that the system indeed enters into a topologically nontrivial phase when we increase $W_\mathrm{B}$ while keeping $n_\mathrm{A}/n_\mathrm{B}<1$, we present as an inset in Fig.~\ref{fig:Topological phase transition} a computation of the averaged real space winding number $\overline\nu$ \cite{Mondragon2014} from the Hamiltonian of the effective tight-binding chain Eq.~\eqref{eq:recursion-chiral-scaled} \cite{SupplementalInformation}.
A value of $\overline\nu=1$ (yellow), indicating a nontrivial phase, is found in the parameter region between the transmission dip and the $n_\mathrm{A}/n_\mathrm{B}=1$ boundary, shown as a white dotted line.
This allows us to characterize the system in this region as a temporal TAI.

Finally, we note that the full topological phase diagram of the disordered SSH model is not achievable in our disordered time-varying photonic medium.
Indeed, at large enough disorder, the TAI phase of the disordered SSH model transitions again into a trivial phase.
This however usually requires negative hopping terms, which would represent here an unrealistic scenario.

\begin{figure*}[t]
    \centering
    \includegraphics[width=\linewidth]{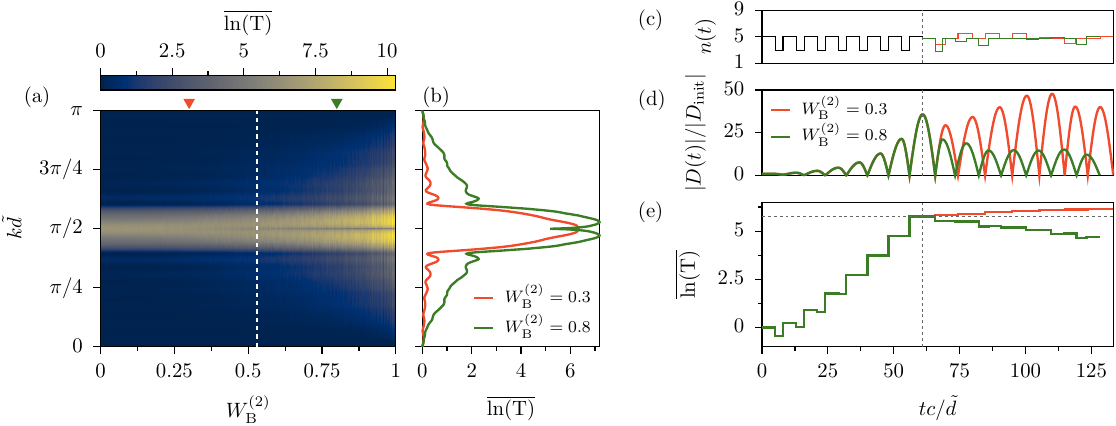}
    \caption{(a) Density plot of the spectrum of $\overline{\ln(\mathrm{T})}$, for increasing disorder $W^{(2)}_\mathrm{B}$ on the second PTC only.
    (b) Cuts of the log-averaged transmission spectrum when the second PTC is in its trivial phase ($W^{(2)}_\mathrm{B}=0.3$) and in its temporal TAI phase ($W^{(2)}_\mathrm{B}=0.8$).
    (c) Domain wall temporal structure $n(t)$ considered, made of a clean PTC (black lines) glued to a disordered PTC, totalizing $30$ slabs. Note that the chiral condition \eqref{eq:chiral condition} makes the length of the second PTC dependent on the disorder strength.
    (d) Normalized amplitude of the displacement field $|D(t)|/|D_\mathrm{init}|$ for $k\tilde{d}=\pi/2$ along the latter temporal structure.
    A disorder-induced temporal topological interface state is visible as a halt followed by a decrease of amplification at the domain wall.
    (e) Log-averaged transmission for $k\tilde{d}=\pi/2$ along the structure, showing a sign change of the amplification rate starting at the domain wall.
    In the whole figure, the indices $n_\mathrm{init}=n_\mathrm{fin}=n^{(1)}_\mathrm{B}=n^{(2)}_\mathrm{B}$, and the contrasts $n^{(1)}_\mathrm{A}/n^{(1)}_\mathrm{B}=0.6$ and $n^{(2)}_\mathrm{A}/n^{(2)}_\mathrm{B}=0.95$, while $W^{(2)}_\mathrm{A}=0$.
    The averaged quantities have been computed over $100$ configurations.
    }
    \label{fig:TTAI interface state}
\end{figure*}

\subsection{Disorder-induced temporal topological interface state}
\label{sec:Disorder-induced temporal topological interface state}

To characterize the properties of the temporal TAI phase, we now consider a time-varying structure featuring a domain wall.
To this end, inspired by the proposal of Ref.~\cite{Yang2025} in the clean chiral case, we stick together two binary PTCs of different topology.
The first one is a clean chiral PTC in its trivial phase, starting from the unmodulated value $n_\mathrm{init}=n_\mathrm{B}^{(1)}=5$, and then alternating with $n^{(1)}_\mathrm{A}/n^{(1)}_\mathrm{B}=0.6$ during $2M^{(1)}$ temporal slabs.
After these $2M^{(1)}+1$ slabs, we switch the modulation to a disordered chiral one starting from $n^{(2)}_\mathrm{A}$ and then alternating with $n^{(2)}_\mathrm{B}=n^{(1)}_\mathrm{B}=5$ and a mean contrast $n^{(2)}_\mathrm{A}/n^{(2)}_\mathrm{B}=0.95$, during $2M^{(2)}$ slabs.
Finally, the medium goes back to its initial refractive index $n_\mathrm{init}$.
As visible from the phase diagram Fig.~\ref{fig:Topological phase transition}, this mean contrast value, together with fixing $W_\mathrm{A}^{(2)}=0$, allows us to tune the second PTC from its trivial phase to its temporal TAI phase by increasing the disorder strength $W^{(2)}_\mathrm{B}$ on its odd slabs.

Typical realizations of this $n(t)$ are presented in Fig.~\ref{fig:TTAI interface state}(c), for two different disorder strengths, and a total duration of $2(M^{(1)}+M^{(2)}+1)=30$ slabs.
We show in Fig.~\ref{fig:TTAI interface state}(a) the log-averaged transmission spectrum of the structure as a function of increasing $W^{(2)}_\mathrm{B}$.
For small disorder, the system features a clear momentum gap (yellow band), originating mainly from the first clean PTC that has a high contrast $n^{(1)}_\mathrm{A}/n^{(1)}_\mathrm{B}=0.6$.
As the disorder is increased in the second PTC, the whole spectrum gets amplified.
Moreover, as the disorder is further increased, it drives the second PTC into its temporal TAI phase, and a sharp dip of transmission starts to develop at the quarter-wave momentum $k\tilde{d}=\pi/2$.
This is clearly seen in Fig.~\ref{fig:TTAI interface state}(b), where we present cuts of the density plot at $W^{(2)}_\mathrm{B}=0.3$ (trivial phase) and $W^{(2)}_\mathrm{B}=0.8$ (TAI phase), two values marked, respectively, by orange and green crosses in the phase diagram Fig.~\ref{fig:Topological phase transition}.
For the considered parameters, the topological transition arises at $W^{(2)}_\mathrm{B}\simeq0.53$ [white dashed line in panel (a)].
Interestingly, we see in panel (a) that a dip is however already present for smaller disorder strengths, so that its onset does not match the transition to the temporal TAI phase.
Indeed, as discussed in Sec.~\ref{sec:Uniform disorder}, a dip of transmission at $k\tilde{d}=\pi/2$ may originate solely from chiral symmetry and is not necessarily linked to topology.

To confirm whether the dip in panel (b) does signal a topological interface state, we look at the normalized amplitude of the total displacement field $|D(t)|/|D_\mathrm{init}|$ for $k\tilde{d}=\pi/2$ in Fig.~\ref{fig:TTAI interface state}(d).
We show here a single realization of disorder, corresponding to the modulation presented in panel (c).
Interestingly, while the field grows inside each slab during the first PTC, a halt of amplification arises precisely at the domain wall once the second PTC is in its temporal TAI phase (green line), making the field localized in time.
While not all disordered configurations would show such a clean localization, the transmission does start decreasing at the domain wall on average, as visible in Fig.~\ref{fig:TTAI interface state}(e), where we consider 100 disorder configurations.
This sign change of amplification rate at the domain wall precisely confirms the presence on average of a localized, disorder-induced, temporal topological interface state.
It leads the average transmission at the chiral momentum to be smaller than the one of the first PTC alone (denoted as an horizontal grey dashed line).
We note that this criterion for the presence of an interface state only involves the chiral momentum, whereas the dip, in contrast, is a relative feature: it compares the transmission at $k\tilde{d}=\pi/2$ with that at neighboring momenta.
It is noteworthy that this temporal interface state, in contrary to the dip in transmission visible in panel (a), only appears once the second PTC is in its TAI phase for which $W^{(2)}_\mathrm{B}>0.53$.
This allows us to clearly identify a disorder-induced topological phase transition in this system, as discussed in details in the SI \cite{SupplementalInformation}.

\section{Breaking the chiral constraint}
\label{sec:Breaking the chiral symmetry}

In our model, we considered up to now an idealized instantaneous modulation of the refractive index.
To explore whether the phenomena we predicted in the previous sections could be realized in a realistic experimental platform, we introduce a constant finite switching time $\tau_{\mathrm{s}}$ between consecutive temporal slabs, during which the index changes.
In particular, every temporal interface $t_m$ between slabs $n_m$ and $n_{m+1}$ is replaced by a sequence of $N_{\mathrm{sub}}$ sub-slabs $ n_{m\to m+1}^j$ of duration $\tau_\mathrm{s}/N_\mathrm{sub}$.

\begin{figure}[t]
\centering
    \includegraphics[width=\columnwidth]{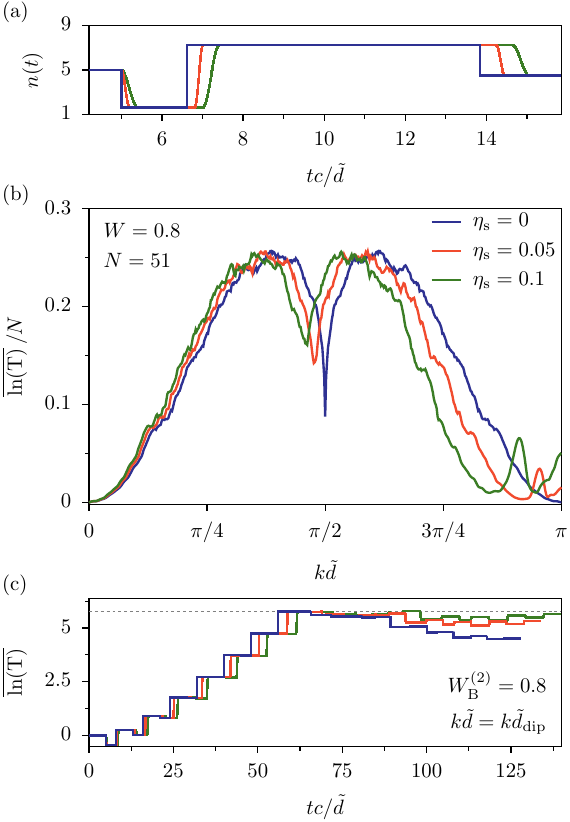}
    \caption{(a) Time-dependent refractive index $n(t)$ with increasing switching time parameter $\eta_\mathrm{s}$. A smooth sinusoidal switching is considered.
    (b) Impact of the finite switching time on the dip in transmission corresponding to the temporal counterpart of Dyson's zero-energy anomaly. The homogeneously disordered temporal structure is the same as the one studied in Fig.~\ref{fig:Dyson - Lyapunov}, with $W=0.8$. 
    (c) Impact of the finite switching time on the disorder-induced temporal interface state, considering the same temporal structure as in Fig.~\ref{fig:TTAI interface state} with $W^{(2)}_\mathrm{B}=0.8$ and $30$ chiral slabs. For each value of $\eta_\mathrm{s}$, the wavenumber is chosen so that it corresponds to the dip in the transmission spectrum.
    The grey dotted line indicates the maximal value of the log-averaged transmission, achieved at the temporal domain wall.
    In the whole figure, data are averaged over $100$ disorder configurations, and $N_\mathrm{sub}=50$ sub-slabs have been considered in-between every chirally-constrained temporal slabs $n_m$.}
    \label{fig:Finite switching time}
\end{figure}

The discrete sequence of now $(2M+1) + 2MN_\mathrm{sub}$ slabs thus reads
\begin{equation}
    \vec{n} = [\, \dots,\, n_{m},\, \vec n_{m\to m+1},\, n_{m+1},\, \dots,\, ],
\end{equation}
where the sequences of sub-slabs
\begin{equation}
    \vec n_{m\to m+1} = [n_{m\to m+1}^1,\, n_{m\to m+1}^2,\, \dots,\, n_{m\to m+1}^{N_\mathrm{sub}}],
\end{equation}
with $n_{m\to m+1}^j = n_{m} + (n_{m+1} - n_m)\sigma(j)$.
The switching function $\sigma(j)$ dictates how the index changes.
We consider a smooth sinusoidal switching, modeled as
\begin{equation}
    \sigma_\mathrm{cosine}(j) = \sin^2\left(\frac{\pi}{2}\frac{j}{N_\mathrm{sub}+1}\right).
\end{equation}
Importantly, while we keep the $2M+1$ temporal slabs $n_m$ to be constrained by the chiral condition, i.e., we keep the phase accumulated by the wave inside them constant as $\varphi_m = \varphi = k\tilde{d}$, the sub-slabs can never be chirally constrained.
Inside every one of them, the wave therefore accumulates a different phase $\varphi^j_{m\to m+1}=kd^j_{m\to m+1}$, where the distance traveled by the wave within one of the sub-slab is
\begin{equation}\label{eq:chiral breaking}
   d^j_{m\to m+1}=\frac{\tau_\mathrm{s}c}{N_\mathrm{sub} n^j_{m \to m+1}}.
\end{equation}
This accumulation of a different phase in every sub-slab breaks the chiral constraint \eqref{eq:chiral condition}, and therefore the mapping to a chiral tight-binding chain on which all the phenomena we discussed in the previous section relies.

Because the durations of the chirally-constrained slabs $n_m$ depend on the values of their refractive indices, the switching time $\tau_\mathrm{s}$ alone does not reflect the abruptness of the index change.
To characterize this abruptness as well as how much the chiral symmetry is broken in the system, we define the averaged and normalized phase accumulated during all the switches of the temporal structure
\begin{equation}\label{eq:eta_s}
    \eta_\mathrm{s} = \frac{1}{N}\sum_{m=1}^{N-1}\sum_{j=1}^{N\mathrm{sub}}\frac{ \overline{\varphi^j_{m\to m+1}} }{\varphi}.
\end{equation}
As shown in the SI \cite{SupplementalInformation}, this parameter can be rewritten as $\eta_\mathrm{s}=\tau_\mathrm{s}/\tau_\mathrm{eff}$, where $\tau_\mathrm{eff}$ is an effective time close to the mean duration of a chiral temporal slab.
When $\eta_\mathrm{s}=0$, no phase is accumulated inside the sub-slabs and the index change is instantaneous, as considered in the previous sections.
As $\eta_\mathrm{s}\to1$, however, the switching time becomes as long as the following temporal slab.

We display in Fig.~\ref{fig:Finite switching time}(a) the time-dependent index $n(t)$ for increasing values of switching times $\eta_\mathrm{s}=0$ (blue), $0.05$ (orange), and $0.1$ (green).
We then compare in Fig.~\ref{fig:Finite switching time}(b) the effects of these switching times on the dip in the exponential transmission growth rate associated to the temporal zero-energy anomaly.
We consider here the same temporal structure as in Sec.~\ref{sec:Temporal Dyson anomaly}, i.e., a homogeneously disordered time-varying medium.
For the cases of non-instantaneous index changes (orange and green), the symmetry around the wavenumber $k\tilde{d}=\pi/2$ has been lifted by the breaking of chiral symmetry.
Moreover, this breaking formally removes the sub-exponential growth.
The dip in the transmission growth rate is nevertheless still clearly identifiable.

Finally, we do the same comparison for the disorder-induced temporal interface state in Fig.~\ref{fig:Finite switching time}(c), where we consider the domain wall temporal structure studied in Sec.~\ref{sec:Disorder-induced temporal topological interface state}.
Because of the breaking of chiral symmetry and as discussed previously, the wavenumber for which we observe the remnant of chiral symmetry is shifted from $k\tilde{d}=\pi/2$.
To look for the topological temporally localized state when $\eta_\mathrm{s}\neq0$, we therefore first compute the log-averaged transmission spectrum and numerically estimate the wavenumber $k\tilde{d}_\mathrm{dip}$ corresponding to the shifted value.
We then show in panel (c) the log-averaged transmission along the temporal structure for this particular wavenumber.
While finite switching times (orange and green lines) are diminishing the de-amplification observed after the domain wall, we still observe a halt of growth in transmission, signaling a disorder-induced topological interface state.
This is measured by the fact that the transmission after the domain wall goes below its maximal value achieved at the latter, indicated as an horizontal grey dotted line.
We note that for longer structures, we may observe another change of growth sign with the transmission increasing again deep in the second PTC.

Together, these results demonstrate that signatures of the temporal counterpart of the physics of disordered 1D chiral chains could be achieved in a realistic time-varying medium with finite switching times.

\section{Conclusions}
\label{sec:Conclusions}

In this work, we have studied the interplay between temporal disorder and topology in time-varying media.
To this end, we have proposed a disordered chiral time-varying medium as a way to probe the temporal counterpart of the physics of 1D disordered chiral chains.
We have identified the counterpart of Dyson's zero-energy anomaly as a sharp dip in the transmission growth rate spectrum of a temporal structure.
This suggests the possible spectral filtering of that wavenumber, which is still amplified but on average increasingly suppressed relative to the rest of the spectrum.
Moreover, temporal disorder has been shown to freeze wave packets, with a group velocity decaying exponentially analogously to Anderson localization \cite{Sharabi2021disordered}.
We thus expect the temporal counterpart of the Dyson anomaly to allow the freezing of a wave packet except for a weak, very narrow component centered at the quarter-wave momentum that would propagate on average longer.
Furthermore, we have shown that the topological phase diagram of the disordered SSH model can be recovered by measuring such dips of transmission growth when considering a disordered binary modulation scheme.
This has allowed us to drive the time-varying medium into a temporal topological Anderson insulator phase, where a disorder-induced topological temporal interface state can localize at a temporal domain wall.

Finally, to put these theoretical results in perspective, we briefly comment their possible experimental realizations.
Using microwave transmission-line metamaterials, order-unity sub-cycle modulations of the effective refractive index have recently been achieved \cite{xiong2025observation,jones2026demonstration}.
Considering a switching time $\tau_\mathrm{s}=1\mathrm{ns}$ as in Ref.~\cite{jones2026demonstration} together with an average refractive index for the metamaterial's effective medium $\overline{n}=15$ \cite{xiong2025observation}, a value of $\eta_\mathrm{s}=0.1$ would correspond to a chiral condition implying an approximate propagation length $\tilde{d}\simeq c\tau_\mathrm{eff}/\overline{n}=0.2\mathrm{m}$ during each temporal slab.
A structure of $N=30$ temporal slabs could therefore be reproduced by a $6\mathrm{m}$-long experiment, placing our results in potential experimental reach.
Another appealing platform is time-varying acoustic metamaterials where a quasi-instantaneously switchable compressibility has been demonstrated \cite{liu2026temporal}.

\begin{acknowledgments}
We acknowledge funding from the European Union through the ERC grant TIMELIGHT under GA101115792 and from the Spanish Ministry for Science, Innovation, and Universities – Agencia Estatal de Investigación (AEI) through Grants No. PID2022-141036NA-I00, PID2021-125894NB-I00, No. CEX2023-001316-M (through the María de Maeztu program for Units of Excellence in Research and Developments) and Grant No. RYC2021-031568-I (Ramón y Cajal program).
\end{acknowledgments}

\bibliography{biblio}

\clearpage
\onecolumngrid

\begin{center}
    \textbf{\large Supplemental Information:\\[0.5em]
    Temporal topology and Dyson anomaly in disordered chiral time-varying media} \\[0.5em]
    Thomas F.\ Allard$^{1,2}$ and Paloma A.\ Huidobro$^{1,2,3}$ \\[0.5em]
    \small{\textit{$^1$Departamento de Física  Teórica de la Materia Condensada, Universidad Autónoma de Madrid, E-28049 Madrid, Spain}} \\
    \small{\textit{$^2$Condensed Matter Physics Center (IFIMAC), Universidad Autónoma de Madrid, E-28049 Madrid, Spain}}\\
    \small{\textit{$^3$Instituto Nicolás Cabrera (INC), Universidad Autónoma de Madrid, E-28049 Madrid, Spain}}
\end{center}

\author{Thomas F.\ Allard} \email{thomas.allard@uam.es}
\affiliation{Departamento de Física  Teórica de la Materia Condensada, Universidad Autónoma de Madrid, E-28049 Madrid, Spain}
\affiliation{Condensed Matter Physics Center (IFIMAC), Universidad Autónoma de Madrid, E-28049 Madrid, Spain}

\author{Paloma A.\ Huidobro} \email{p.arroyo-huidobro@uam.es}
\affiliation{Departamento de Física Teórica de la Materia Condensada, Universidad Autónoma de Madrid, E-28049 Madrid, Spain}
\affiliation{Condensed Matter Physics Center (IFIMAC), Universidad Autónoma de Madrid, E-28049 Madrid, Spain}
\affiliation{Instituto Nicolás Cabrera (INC), Universidad Autónoma de Madrid, E-28049 Madrid, Spain}

\setcounter{equation}{0}
\setcounter{figure}{0}
\setcounter{table}{0}
\setcounter{page}{1}
\setcounter{section}{0}
\renewcommand{\theequation}{S\arabic{equation}}
\renewcommand{\thefigure}{S\arabic{figure}}
\renewcommand{\thetable}{S\arabic{table}}
\renewcommand{\thesection}{S\arabic{section}}
\renewcommand{\thepage}{S\arabic{page}}

\makeatletter
\let\addcontentsline\SIsaved@addcontentsline  
\makeatother
\tableofcontents

\section{Temporal transfer matrix method}
Although standard in the literature, we derive here for completeness the transfer matrix recursion Eq.~\eqref{eq:transfer matrix}.
From the source-free Maxwell equations $ \nabla\times\mathbf E = -\partial_t \mathbf B$, $\nabla\times\mathbf H = \partial_t \mathbf D$, $\nabla\cdot\mathbf D = 0$ and $\nabla\cdot\mathbf B = 0$, together with the constitutive relations $\mathbf H = \mathbf B/\mu_0$ and $\mathbf E = \mathbf D/\varepsilon(t)$, we have, considering a transverse wave with $\mathbf D = D(t) \e^{\ii k x}\hat y$ and $\mathbf B = B(t) \e^{\ii k x}\hat z$, the matrix relation
\begin{equation}
    \ii\partial_t
    \begin{pmatrix} D \\ B \end{pmatrix}
    =
    \begin{pmatrix} 0 & k/\mu_0 \\ k/\varepsilon(t) & 0 \end{pmatrix}
    \begin{pmatrix} D \\ B \end{pmatrix}.
\end{equation}
Solving inside a given temporal slab $m$ during which $n(t)=n_m=\sqrt{\varepsilon_m/\epsilon_0}$ is constant leads to the harmonic oscillator equation
\begin{equation}\label{eq:harmonic oscillator}
  \partial_t^2 D
  = -\omega_m^2 D,
\end{equation}
with $\omega_m = ck/n_m$ the wave's frequency during the slab $m$.
Using the fact that $D$ and $B$ are the continuous fields at a temporal interface, so that $D(t_j^+) = D(t_j^-)$ and $B(t_j^+) = B(t_j^-)$, we define interface fields $D_j \equiv D(t_j)$ and $B_j \equiv B(t_j)$.
We recall that a temporal interface $t_j$ separates the slabs $n_j$ and $n_{j+1}$.
During the slab $m$, one has then the following solution of Eq.~\eqref{eq:harmonic oscillator} for the displacement field:
\begin{equation}\label{eq:Dslab}
  D(t_{m-1}+t) = \cos(\omega_m t) D_{m-1} - \ii\frac{1}{Z_m}\sin(\omega_m t) B_{m-1}, 
\end{equation}
with $Z_m = \sqrt{\mu_0/\epsilon_m}$ the wave impedance in the slab $m$ and where we used that $\dot D(t_{m-1}) = -(\ii k/\mu_0) B_{m-1}$.
The same calculation for the magnetic field and evaluating the equations at $t=\Delta t_m$ leads us to the transfer matrix equation in the $(D,B)$ basis
\begin{equation}\label{eq:transfer matrix DB}
  \begin{pmatrix} D_m \\ B_m \end{pmatrix}
  = \mathbf{T}^{D,B}_m
  \begin{pmatrix} D_{m-1} \\ B_{m-1} \end{pmatrix},
\end{equation}
with the matrix
\begin{equation}\label{eq:U_m}
    \mathbf{T}^{D,B}_m =
  \begin{pmatrix}
    \cos\varphi_m & -\ii Z_m^{-1}\sin\varphi_m \\
    -\ii Z_m\sin\varphi_m & \cos\varphi_m
  \end{pmatrix}.
\end{equation}
Defining now the forward and backward modes of the displacement field during the slab $m$
\begin{equation}\label{eq:Dpm}
  D(t_{m-1}+t) = D_m^{+} \e^{-\ii \omega_m t}
       + D_m^{-}\e^{+\ii \omega_m t},
\end{equation}
and similarly for the magnetic field
\begin{equation}\label{eq:Bpm}
  B(t_{m-1}+t) = Z_m\left( D_m^{+} \e^{-\ii \omega_m t}- D_m^{-} \e^{+\ii \omega_m t}\right),
\end{equation}
we obtain that the $(D,B)$ and $(D^+,D^-)$ basis are related through 
\begin{equation}\label{eq:V_mP_m}
 \begin{pmatrix} D_{m} \\ B_{m} \end{pmatrix}
  = \mathbf{V}_m \mathbf{P}_m \begin{pmatrix} D_m^{+} \\ D_m^{-} \end{pmatrix},
\end{equation}
with
\begin{equation}
      \mathbf{V}_m = \begin{pmatrix} 1 & 1 \\ Z_m & -Z_m \end{pmatrix}
\end{equation}
and
\begin{equation}
      \mathbf{P}_m = \begin{pmatrix} e^{-\ii \varphi_m} & 0 \\ 0 & e^{\ii \varphi_m} \end{pmatrix}.
\end{equation}
Using the relation \eqref{eq:transfer matrix DB}, one thus obtains the transfer matrix equation in the $(D^+,D^-)$ basis
\begin{equation}\label{eq:transfer matrix D+D-}
    \begin{pmatrix} D_{m+1}^+ \\ D_{m+1}^- \end{pmatrix}
    = \mathbf{T}^\pm_m \begin{pmatrix} D_{m}^+ \\ D_{m}^- \end{pmatrix},
\end{equation} 
with $\mathbf{T}^\pm_m = \mathbf{P}_{m+1}^{-1} \mathbf{V}_{m+1}^{-1} \mathbf{T}_{m+1}^{D,B} \mathbf{V}_m \mathbf{P}_m$.
Moreover, evaluating Eqs.~\eqref{eq:Dpm}-\eqref{eq:Bpm} at $t=0$ together with Eqs.~\eqref{eq:transfer matrix DB} and \eqref{eq:V_mP_m}, one finds the relation $\mathbf{T}^{D,B}_m = \mathbf{V}_m \mathbf{P}_m \mathbf{V}_m^{-1}$.
This simplifies the transfer matrix equation in the $(D^+,D^-)$ basis as
\begin{equation}\label{eq:Tmpm SI}
    \mathbf{T}^\pm_m = \mathbf{V}_{m+1}^{-1} \mathbf{V}_m \mathbf{P}_m = \mathbf{S}_m \mathbf{P}_m,
\end{equation}
with $\mathbf{S}_m \equiv \mathbf{V}_{m+1}^{-1} \mathbf{V}_m$ the matrix containing the temporal transmission and reflection coefficients defined in the main text.
The evolution through the whole structure thus reads in the $(D^+,D^-)$ basis
\begin{equation}\label{eq:Mpm}
    \begin{pmatrix} D_{N}^+ \\ D_{N}^- \end{pmatrix}
    = \mathbf{M}^\pm_N
    \begin{pmatrix} D_1^+ \\ 0 \end{pmatrix},
\end{equation}
with $\mathbf{M}^\pm_N = \mathbf{T}^\pm_{N-1}\dots \mathbf{T}^\pm_{1}$, while it reads in the $(D,B)$ basis
\begin{equation}
    \begin{pmatrix} D_{N-1} \\ B_{N-1} \end{pmatrix}
    = \mathbf{M}^{D,B}_N
    \begin{pmatrix} D_0 \\ B_0 \end{pmatrix},
\end{equation}
with $\mathbf{M}^{D,B}_N = \mathbf{T}^{D,B}_{N-1}\dots \mathbf{T}^{D,B}_{1}$, and where $D_0=D_1^+$ and $B_0=Z_1 D_1^+$ from Eqs.~\eqref{eq:Dpm}-\eqref{eq:Bpm} and the fact that only a forward propagating wave is present before turning on the modulation.

\section{Recursion relation, Lyapunov exponent and transmission}

In the main text, we use the $(D^+,D^-)$ basis Eq.~\eqref{eq:Mpm} to compute the transmission $\mathrm{T}$.
To realize a mapping to a disordered chiral tight-binding chain, we however need to rewrite the problem in the form of a recursion relation.
Isolating the displacement interface field in the transfer matrix equation \eqref{eq:transfer matrix DB}, one arrives at the recursion
\begin{equation}
    D_m = \left( \cos\varphi_m + \frac{Z_{m-1}}{Z_m}\frac{\sin\varphi_m}{\sin\varphi_{m-1}}\cos\varphi_{m-1} \right)D_{m-1} - \left( \sin\varphi_m \sin\varphi_{m-1} + \frac{\sin\varphi_m}{\sin\varphi_{m-1}}\cos^2\varphi_{m-1} \right) \frac{Z_{m-1}}{Z_m} D_{m-2},
\end{equation}
where we assumed that $\sin\varphi_m\neq0 \;\; \forall \;\;m$.
Rearranging the terms, one obtains the recursion relation Eq.~\eqref{eq:recursion-general} of the main text, which, as detailed there, leads to the chiral recursion Eq.~\eqref{eq:recursion-chiral}.
Such a tight-binding equation can be written in the matrix form
\begin{equation}
    \begin{pmatrix} D_{m+1} \\ D_m \end{pmatrix}
  = \mathbf{T}_m
  \begin{pmatrix} D_{m} \\ D_{m-1} \end{pmatrix},
\end{equation}
where, for the case of zero-energy, i.e., $\epsilon=\cos k\tilde{d}=0$, the matrix
\begin{equation}
 \mathbf{T}_m = \begin{pmatrix} 0 & -\rho_m \\ 1 & 0 \end{pmatrix}.
\end{equation}
The evolution through the whole structure thus reads
\begin{equation}
    \begin{pmatrix} D_{N} \\ D_{N-1} \end{pmatrix}
    = \mathbf{M}_N
    \begin{pmatrix} D_1 \\ D_0 \end{pmatrix},
\end{equation}
where we defined $D_N \equiv D(t_{N-1}+\Delta t_N)$, with $\Delta t_N=n_N\tilde{d}/c$, is the displacement field at the end of the measurement, after the last temporal slab $n_N$.
Here the product of random matrices $\mathbf{M}_N = \mathbf{T}_{N-1}\dots \mathbf{T}_1$.
The Lyapunov exponent of the disordered system at zero-energy is then defined as in the main text as \cite{Comtet2013}
\begin{equation}\label{eq:lyapunov SI}
    \gamma(0) = \lim_{N\to\infty}\frac{1}{N}\ln\left\| \mathbf{M}_N \right\|,
\end{equation}
with the Frobenius norm $\|\mathbf{M}\|=(1/\sqrt{2})\sqrt{|\mathbf{M}_{11}|^2+|\mathbf{M}_{12}|^2+|\mathbf{M}_{21}|^2+|\mathbf{M}_{22}|^2}$.
\\ \\
In the system under consideration, this Lyapunov exponent can be computed analytically.
We consider for generality a binary modulation as in Sec.~\ref{sec:Temporal topological Anderson insulator} of the main text, with
\begin{equation}
        n_m =
        \begin{cases}
        n_{\mathrm{A},j=m/2}, & \text{$m$ even}, \\
        n_{\mathrm{B},j=(m-1)/2}, & \text{$m$ odd}.
        \end{cases}
\end{equation}
The initial and final slabs are fixed to $n_1 = n_{\mathrm{B},0}=n_N = n_{\mathrm{B},M} = n_\mathrm{B}$, and the total number of temporal slab $N=2M+1$, with $M$ the number of cells.
By noting that the product of two consecutive transfer matrices $\mathbf{T}_{m+1}\mathbf{T}_m$ is diagonal, one can rewrite the matrix $\mathbf{M}_N=(\mathbf{T}_{2M} \mathbf{T}_{2M-1}) \dots (\mathbf{T}_2 \mathbf{T}_1)$ as a product of $M$ diagonal matrices and find
\begin{equation}
    \mathbf{M}_N = (-1)^M \begin{pmatrix} \prod_{j=1}^M \frac{n_{\mathrm{B},j}}{n_\mathrm{A},j} & 0 \\ 0 & \prod_{j=0}^{M-1}\frac{n_{\mathrm{A},j+1}}{n_\mathrm{B},j} \end{pmatrix} = (-1)^M\begin{pmatrix} \eta & 0 \\ 0 & \eta^{-1} \end{pmatrix},
\end{equation}
where we defined $\eta=\prod_{j=1}^M \frac{n_{\mathrm{B},j}}{n_\mathrm{A},j}$ and where we used that $n_{\mathrm{B},0} = n_{\mathrm{B},M}$.
One then obtains the Lyapunov exponent
\begin{equation}
    \gamma(0) = \lim_{N\to\infty}\frac{1}{2N}\ln\left(\eta^2 + \frac{1}{\eta^2}\right).
\end{equation}
Using the fact that at large $N$, the limit is dominated by $\max(\eta^2,1/\eta^2)$, and noting that this maximum can be rewritten as $\exp(|\ln(\eta^2)|)$, one obtains
\begin{align}\label{eq:lyapunov SI calculated}
    \gamma(0) =&\; \lim_{N\to\infty}\frac{1}{N}|\ln(\eta)| \nonumber \\
    =&\; \lim_{N\to\infty}\frac{1}{N}\left|\sum_{j=1}^M  \ln \frac{n_{\mathrm{B},j}}{n_\mathrm{A},j} \right| \nonumber \\
    =&\; \frac{1}{2}\left| \langle\ln(n_\mathrm{B})\rangle - \langle\ln(n_\mathrm{A})\rangle \right|,
\end{align}
with $\langle x \rangle = (1/M)\sum_{j=1}^Mx_j$ an average over the temporal structure.
Eq.~\eqref{eq:lyapunov SI calculated} recovers the formula of the zero-energy Lyapunov exponent or inverse localization length of the disordered SSH model, as the asbolute value of the difference between the log-averaged inter- and intra-cell couplings \cite{Asboth2016}.
The topological phase of the SSH model corresponds here to $\langle\ln(n_\mathrm{A})\rangle > \langle\ln(n_\mathrm{B})\rangle$ \cite{Asboth2016}.
Here, at zero-energy or $k\tilde{d}=\pi/2$, these intra- and inter-cell couplings are $Z_\mathrm{A}/Z_0=1/n_\mathrm{A}$ and $Z_\mathrm{B}/Z_0=1/n_\mathrm{B}$, as visible from Eq.~\eqref{eq:recursion-chiral} of the main text.
We see that for a uniform disorder with $\langle \ln (n_\mathrm{B}) \rangle=\langle \ln(n_\mathrm{A}) \rangle$, one has $\gamma(0)=0$.
\\ \\
According to Birkhoff’s ergodic theorem, the averages along the structure of Eq.~\eqref{eq:lyapunov SI calculated} can be evaluated in the limit of $N\to\infty$ as ensemble averages over the different disordered configurations of the system \cite{Mondragon2014}, so that $\gamma(0)=|\overline{\ln(n_\mathrm{B})} - \overline{\ln(n_\mathrm{A})}|/2$.
Considering, as in the main text, indices $n_{\mathrm{A},j} = n_\mathrm{A}(1+x_{\mathrm{A},j})$ and $n_{\mathrm{B},j} = n_\mathrm{B}(1+x_{\mathrm{B},j})$, with $x_{\mathrm{A/B},j}$ chosen, importantly, from a uniform continuous distribution $\mathcal{U}(-W_{\mathrm{A/B}},+W_{\mathrm{A/B}})$ whose probability density $f(x)=1/2W_{\mathrm{A/B}}$, an analytical calculation of the averages over $x_\mathrm{A}$ and $x_\mathrm{B}$ leads to the expression Eq.~\eqref{eq:gamma0 dimerized}-\eqref{eq:I(W)} of the main text.
\\ \\
We now prove the link between the transmission growth rate and the zero-energy Lyapunov exponent, i.e., Eq.~\eqref{eq:Lyapunov Transmission} of the main text.
Returning to the $(D^+,D^-)$ basis, one finds that $\mathbf{T}_m^\pm = \mathbf{Q}^{-1}\mathbf{T}_m\mathbf{Q}$, with the matrix
\begin{equation}
    \mathbf{Q} = \begin{pmatrix} -\ii & +\ii \\ 1 & 1 \end{pmatrix}.
\end{equation}
This leads the total transfer matrix $\mathbf{M}^\pm_N=\mathbf{Q}^{-1} \mathbf{M}_N \mathbf{Q}$, so that
\begin{equation}
    \mathbf{M}_N^\pm = \frac{1}{2}(-1)^M\begin{pmatrix} \eta^{-1} + \eta & \eta^{-1} - \eta \\ \eta^{-1} - \eta & \eta^{-1} + \eta \end{pmatrix}.
\end{equation}
By definition, since the initially propagating field is only forward-propagating, the transmission coefficient is the square modulus of the top left element of $\mathbf{M}_N^\pm$, while the reflection coefficient is the square modulus of the bottom left one, so that these coefficients can be calculated analytically as $\mathrm{T}=(\eta+\eta^{-1})^2/4$ and $\mathrm{R}=(\eta-\eta^{-1})^2/4$.
One therefore finds
\begin{align}
    \lim_{N\to\infty}\frac{1}{2N}\ln(\mathrm{T}) =&\; \lim_{N\to\infty}\frac{1}{N}\ln(\eta+\eta^{-1}) \nonumber \\
    =&\; \lim_{N\to\infty}\frac{1}{N}\ln(\max(\eta,\eta^{-1})) \nonumber \\
    =&\; \lim_{N\to\infty}\frac{1}{N}\left| \ln(\eta)\right| \nonumber \\
    =&\; \gamma(0),
\end{align}
namely, the Lyapunov exponent of the zero-energy recursion Eq.~\eqref{eq:recursion-chiral}, which corresponds to a disordered off-diagonal tight-binding chain, exactly equals half the per-slab exponential growth rate of the transmission $\mathrm{T}$ of a disordered chiral photonic time crystal in the long-time limit.
Note that in this work we have defined the Lyapunov exponent in Eq.~\eqref{eq:lyapunov SI} through $N$, i.e., the number of slabs, which for large $N$ equals the number of \textit{sites} of the effective tight-binding chain.
This leads to a factor $2$ difference with an exponent defined through $M$, i.e., the number of \textit{cells} of a dimerized chain.

\section{Real space winding number}

In this section, we detail the computation of the real space winding number $\nu$ discussed in Sec.~\ref{sec:Temporal topological Anderson insulator}.
To this end, we rewrite the chiral tight-binding chain equation \eqref{eq:recursion-chiral-scaled} of the main text as the eigenproblem
\begin{equation}\label{eq:eigenvalue equation}
H\,\boldsymbol{\mathcal{D}} = \epsilon\,\boldsymbol{\mathcal{D}},
\end{equation}
with the scaled displacement fields $\boldsymbol{\mathcal{D}} = \left( \mathcal{D}_1, \mathcal{D}_2, \mathcal{D}_3, \dots, \mathcal{D}_{N-1} \right)^T$ as eigenstates.
Considering a binary disordered modulation as in Sec.~\ref{sec:Temporal topological Anderson insulator} of the main text, the effective Hamiltonian matrix $H$ of the above equation can be written as the one of a disordered dimerized chain
\begin{equation}\label{eq:H SI}
  H = \begin{pmatrix}
    0 & g_2 & & & \\
    g_2 & 0 & g_3 & & \\
    & g_3 & 0 & \ddots & \\
    & & \ddots & \ddots & g_{2M} \\
    & & & g_{2M} & 0
  \end{pmatrix} =
  \begin{pmatrix}
    0 & v_1 & & & \\
    v_1 & 0 & w_1 & & \\
    & w_1 & 0 & \ddots & \\
    & & \ddots & \ddots & v_M \\
    & & & v_M & 0
  \end{pmatrix},
\end{equation}
with the intra- and inter-cell couplings reading as, respectively,
\begin{equation}\label{eq:coupling v}
  v_j = \frac{Z_{\mathrm{A},j}}{\sqrt{(Z_{\mathrm{B},j-1} + Z_{\mathrm{A},j}) (Z_{\mathrm{A},j} + Z_{\mathrm{B},j})}}, \quad j=1,\dots,M
\end{equation}
and
\begin{equation}\label{eq:coupling w}
  w_j = \frac{Z_{\mathrm{B},j}}{\sqrt{(Z_{\mathrm{A},j} + Z_{\mathrm{B},j}) (Z_{\mathrm{B},j} + Z_{\mathrm{A},j+1})}}, \quad j=1,\dots,M-1.
\end{equation}
Here, we recall that the temporal structure under consideration is composed of $N=2M+1$ slabs, with $M$ the number of temporal cells.
This leads to $2M$ temporal interfaces, so that the modulated part of the structure, i.e., slabs $m\in[2,N-1]$, maps to a disordered SSH model with an even number of sites.
\\ \\
To define a topological invariant for this disordered Hamiltonian, we then follow Ref.~\cite{Mondragon2014} and define the flat band Hamiltonian $F = P_+ - P_-$, where $P_{+(-)}=\Psi_{+(-)}\Psi_{+(-)}^\dagger$ is the projection operator onto the positive (negative) part of the spectrum of $H$, with $\Psi_{+(-)}$ the matrix containing the corresponding positive (negative) spectrum eigenvectors.
$F$ shares the same eigenvectors as $H$, conserves its chiral symmetry, but has eigenvalues $\pm\;1$.
A quantized real-space winding number can then be defined in the thermodynamic limit as \cite{Mondragon2014,Meier2018,Ding2026}
\begin{equation}\label{eq:nu}
    \nu = \frac{1}{2M}\mathrm{Tr}\left\{ SF\left[F,X\right]\right\},
\end{equation}
with $X=\mathrm{Diag}(1,1,2,2,\dots,M,M)$ the cell position operator, and $S=\mathbb{1}_M \otimes \sigma_z $ the chiral symmetry operator.
In practice, for a finite system we compute the real-space winding $\nu$ in a restricted window of eigenvectors consisting only of the bulk cells $M'<M$ of the system.
Importantly, the real space winding number $\nu$ stays quantized for any amount of chirally preserving disorder \cite{Mondragon2014}.
In the inset of Fig.~\ref{fig:Topological phase transition} of the main text, $M'=250$ bulk cells were considered as well as an average over 10 disorder realizations.

\section{Additional results on the disorder-induced temporal interface state}

\begin{figure*}[t]
    \centering
    \includegraphics[width=\linewidth]{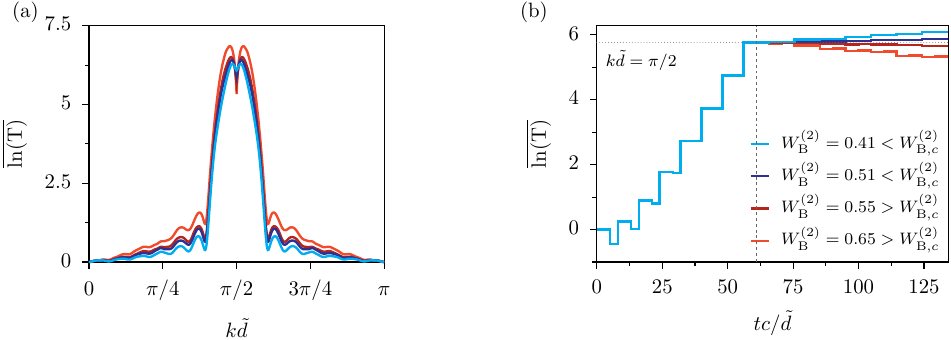}
    \caption{Disorder-induced temporal interface state in the same domain wall structure as in the main text. (a) Log-averaged transmission spectrum comparing the cases when the second PTC is slightly below the topological phase transition (blue and cyan lines) and slightly above it (red and orange lines).
    Due to the large disorder strength, all cases feature a dip at the chiral momentum $k\tilde{d}=\pi/2$.
    (b) Log-averaged transmission for $k\tilde{d}=\pi/2$ along the same temporal structures, demonstrating the absence (blue and cyan lines) and presence (red and orange lines) of a disorder-induced temporal interface state at the domain wall (vertical grey dashed line), when the disorder strength is right below or above the predicted topological phase transition.
    In the whole figure, the indices $n_\mathrm{init}=n_\mathrm{fin}=n^{(1)}_\mathrm{B}=n^{(2)}_\mathrm{B}$, and the contrasts $n^{(1)}_\mathrm{A}/n^{(1)}_\mathrm{B}=0.6$ and $n^{(2)}_\mathrm{A}/n^{(2)}_\mathrm{B}=0.95$, while $W^{(2)}_\mathrm{A}=0$.
    The averaged quantities have been computed over $500$ configurations.
    }
    \label{fig:SI - TTAI interface state}
\end{figure*}

As discussed in the main text, the development of a dip in the transmission spectrum as the disorder strength increases does not necessarily confirm the formation of a disorder-induced temporal interface state.
In the domain wall temporal structure considered in Sec.~\ref{sec:Disorder-induced temporal topological interface state} of the main text, where $W^{(2)}_\mathrm{A}=0$ and $n^{(2)}_\mathrm{A}/n^{(2)}_\mathrm{B}=0.95$, the second PTC features a topological phase transition to a temporal TAI phase at the critical disorder $W^{(2)}_\mathrm{B,c}\simeq0.53$, as calculated analytically from equaling Eq.~\eqref{eq:gamma0 dimerized} to zero.
\\ \\
To study in more detail the disorder-induced transition, we show in Fig.~\ref{fig:SI - TTAI interface state}(a) the log-averaged transmission spectrum of the same domain-wall structure, but considering four values of disorder strength, two slightly below ($W^{(2)}_\mathrm{B}=0.41$ and $0.51$, blue and cyan lines) and two slightly above ($W^{(2)}_\mathrm{B}=0.55$ and $0.65$, red and orange lines) the transition.
Because the amplification rate at the chiral wavenumber $k\tilde{d}=\pi/2$ is protected from additional amplification coming from the chiral disorder, as discussed in Sec.~\ref{sec:Uniform disorder}, these large values of disorder strength all give rise to a dip in transmission at that wavenumber.
\\ \\
Looking at the log-averaged transmission at $k\tilde{d}=\pi/2$ along the temporal structure in Fig.~\ref{fig:SI - TTAI interface state}(b), however, we observe a clear difference between the two cases.
The structures with the second PTC in its trivial phase (blue and cyan lines), while featuring the above-mentioned dip, still present an increase of transmission after the domain wall, indicated by the vertical grey dashed line.
The structures with a second PTC in its temporal TAI phase (red and orange lines), however, feature a clear halt of amplification at the domain wall, with $\overline{\ln(\mathrm{T})}$ decreasing after it.
Therefore, we can unambiguously attribute this localized temporal interface state to the predicted disorder-induced topological phase transition.

\section{Finite switching time}

In this section, we detail our definition of the switching time parameter $\eta_s$.
As discussed in the main text, when considering a finite switching time $\tau_s$ between two chirally-constrained temporal slabs $n_m$ and $n_{m+1}$, we discretize the switch into $N_\mathrm{sub}$ sub-slabs of indices $n^j_{m \to m+1} = n_m + (n_{m+1} - n_m)\sigma(j)$, with $j=1,\dots,N_\mathrm{sub}$ and the smooth sinusoidal switching function
\begin{equation}
    \sigma_\mathrm{cosine}(j) = \sin^2\left(\frac{\pi}{2}\frac{j}{N_\mathrm{sub}+1}\right).
\end{equation}
By definition, the durations of these sub-slabs cannot be constrained with respect to their indices, so that in every one of them the wave inevitably accumulates a phase
\begin{equation}\label{eq:chiral breaking SI}
    \varphi^j_{m\to m+1}=kd^j_{m\to m+1},
\end{equation}
which formally breaks the chiral symmetry of the system, and hence our mapping to a chiral tight-binding chain.
Here,
\begin{equation}\label{eq:chiral breaking distance SI}
   d^j_{m\to m+1}=\frac{\tau_\mathrm{s}c}{N_\mathrm{sub} n^j_{m \to m+1}}
\end{equation}
is the distance traveled by the wave within the sub-slab.
Because the durations $\Delta t_m$ of the chirally-constrained slabs $n_m$ scale with their indices, the switching time parameter $\tau_s$ alone does not, however, indicate the relative abruptness of the index change nor the proper breaking of chiral symmetry.
Since what is breaking chiral symmetry is precisely the accumulated phase, we characterize it through the parameter
\begin{equation}\label{eq:eta_s SI}
    \eta_\mathrm{s} = \frac{1}{N}\sum_{m=1}^{N-1}\sum_{j=1}^{N\mathrm{sub}}\frac{ \overline{\varphi^j_{m\to m+1}} }{\varphi},
\end{equation}
which represents the averaged and normalized phase accumulated during all the switches of the temporal structure.
Considering the continuum limit $N_\mathrm{sub}\to\infty, \; j/N_\mathrm{sub}\to x$, we can integrate over the switching function $\sigma(x)$ and rewrite the switching time parameter as
\begin{equation}
    \eta_\mathrm{s} = \frac{1}{NN_\mathrm{sub}}\frac{\tau_\mathrm{s}c}{\tilde{d}} \sum_{m=1}^{N-1}\sum_{j=1}^{N\mathrm{sub}}\frac{1}{n^j_{m \to m+1}} \underset{N_\mathrm{sub}\to\infty}{=} \frac{1}{N}\sum_{m=1}^{N-1}\frac{\tau_\mathrm{s}}{\sqrt{\Delta t_m \Delta t_{m+1}}} \equiv \frac{\tau_\mathrm{s}}{\tau_\mathrm{eff}},
\end{equation}
where we defined the effective time
\begin{equation}
    \tau_\mathrm{eff} = \frac{1}{ \frac{1}{N}\sum_{m=1}^{N-1}\frac{1}{\sqrt{\Delta t_m \Delta t_{m+1}}} }.
\end{equation}
In the long-time limit $N\to\infty$ and considering an homogeneously disordered structure with $n_m=n_0(1+x_m)$, $x_m\in\mathcal{U}(-W,W)$, this effective time can be evaluated as $\tau_\mathrm{eff} = \Delta t_0(1+\sqrt{1-W^2})/2$, where $\Delta t_0=n_0\tilde{d}/c$ is the mean duration of a chiral temporal slab.
For the values of disorder considered, the parameter $\eta_\mathrm{s}$ is thus close to the ratio between the switching time $\tau_\mathrm{s}$ and the mean duration of a chiral slab $\Delta t_0$.

\end{document}